\documentclass{aastex701}
\usepackage[T1]{fontenc}
\usepackage{float}

\usepackage{graphicx}
\usepackage{amsmath}

\begin{document}

\title{Diagnostics of Solar Photospheric Magnetic Fields Using G-Band Polarization Signals}

\author{Malay Shukla}
\affiliation{Department of Physics, Indian Institute of Technology Delhi, Hauz Khas, New Delhi, Delhi 110016, India}
\email{malayshukla1@hotmail.com}

\author{Sergiy Shelyag}
\affiliation{College of Science and Engineering, Flinders University, GPO Box 2100, Adelaide, SA 5001, Australia}
\email{sergiy.shelyag@flinders.edu.au}

\author{Nitin Yadav}
\affiliation{Department of Physics, Indian Institute of Technology Delhi, Hauz Khas, New Delhi, Delhi 110016, India}
\email{nitnyadv@gmail.com}


\begin{abstract}


We investigate the diagnostic potential of the Stokes~$V$ polarization signal in the CH-dominated G band near 430.4~nm using three-dimensional MHD simulations and polarized radiative transfer. Due to line blending, molecular transition structure, and varying effective Land\'{e} factors, these CH transitions produce frequently single-lobed Stokes~$V$ profiles rather than classic symmetric Zeeman splitting. Our results reveal three distinct characteristics of the CH signal: (1)~the unsigned Stokes~$V$ area exhibits a moderate positive correlation with the line-of-sight magnetic field ($B_z$) (2)~the CH profile morphology is significantly richer than that of nearby Fe~I lines; and (3)~the extreme asymmetries observed in CH profiles do not simply reflect stronger signals originating from stronger fields. These findings demonstrate the unique capabilities of molecular lines for solar magnetic diagnostics while highlighting the necessity of inversion methods tailored specifically to G-band polarimetry.

\end{abstract}


\section{Introduction}
Magnetic fields permeate the solar atmosphere across a wide range of spatial scales, extending from prominent sunspots down to small-scale, localized flux concentrations \citep{Deinzer_1984a, Deinzer_1984b, Muller_1985, Knoelker_1991, schrijver1998, Dominguez2002, Kontogiannis_2020,de_Wijn_2008_small_scale}.
While large-scale magnetic features are routinely probed using atomic spectropolarimetry, detecting and characterizing small-scale fields \citep{Solanki_1993} demands diagnostics that combine high spatial resolution with sensitivity to complex radiative transfer effects \citep{stenflo2013solar}. This requirement arises because these magnetic structures frequently occupy spatial scales near or below the resolution limits of current instruments, leading to severe polarization signal cancellation if unresolved. Furthermore, they are embedded within a highly inhomogeneous atmosphere characterized by steep gradients in temperature, velocity, and magnetic field strength \citep{Danilovic_2009}, which fundamentally alter the asymmetric formation profiles of polarized spectral lines \citep{Landi_2004, Shelyag_2007_stokes}.

A key tool for investigating these small-scale features is the G band, a wavelength range around 430.5~nm \citep{steiner_bruls_2001}, dominated by CH molecular absorption lines \citep{Jorgensen_1996, berdyugina_solanki_2002, Berdyugina_2003}. G-band bright points serve as reliable markers for strong magnetic concentrations; local evacuation within magnetic flux tubes causes an opacity reduction and  a corresponding surface depression, allowing deeper, hotter layers to enhance the observed continuum intensity \citep{Berger_Title_1995, Berger_1998, Kiselman2000TheFO, Schussler_2003, Shelyag_2004, Sanchez_2004, Beck_2007, Ishikawa_2007, Riethmuller_2017}. However, most previous observational and modeling efforts \citep{Almeida_2001} have primarily treated this brightness contrast as an indirect proxy for magnetic field strength \citep{Rutten_2001, Leenaarts_2006, Schnerr_2011, criscouli_uitenbroek_2014, Calvo_nmbp_2016}, rather than fully exploiting the direct spectropolarimetric signatures of the molecular lines themselves.

This contrast enhancement and its high observational accessibility have made the G-band a benchmark diagnostic for diffraction-limited imaging of small-scale photospheric structures in both quiet-Sun and plage environments \citep{Uitenbroek_Trits_2006}. Comprehensive radiative magnetoconvection simulations and observations have characterized the underlying physical mechanisms, directly linking magnetic flux concentrations and the associated Wilson depression to localized intensity enhancements \citep[e.g.][]{Carlsson_2004, zakharov_2005, Khomenko_2005, Stein_2006, Cheung_2008}. These modeling efforts have been complemented by center-to-limb contrast analyses \citep{langhans2002center, Langhans_2D_2002, Langhans_2004} and space-based observations mapping internetwork magnetic elements as distinct bright points \citep{de_Wijn_2008}.
More recent high-resolution observations with the Daniel K. Inouye Solar Telescope \citep{Rimmele_2020}, together with radiation-MHD simulations using the MURaM code \citep{Vogler_2005}, have revealed fine-scale G-band striations associated with small-scale magnetic structuring and localized variations in photospheric opacity \citep{Van_Kooten_2024, Bahauddin_2024, Kuridze_2025}. These observations and simulations further demonstrate the utility of G-band intensity for probing the morphological and thermodynamic properties of small-scale magnetic features.


While intensity contrast offers an indirect signature, the spectropolarimetric properties of the G band provide a more direct probe of photospheric magnetic fields. Theoretical studies \citep{berdyugina_solanki_2002, Uitenbroek_2004} have demonstrated that CH molecular transitions generate measurable Stokes~$V$ signals in magnetized regions. In contrast to atomic lines that typically exhibit antisymmetric Zeeman splitting, CH Stokes~$V$ profiles often appear single-lobed or highly asymmetric due to overlapping transitions with varying magnetic sensitivities. This complex behavior poses a clear challenge to conventional Zeeman-based inversion methods. \citet{Uitenbroek_2004} noted that the spectral range around 430.4 nm, slightly blue-ward of the traditional G-band center, contains stronger and cleaner CH polarization signatures. However, the diagnostic utility of this specific wavelength range within realistic, three-dimensional (3D) magnetoconvective atmospheres remains largely unquantified. In particular, the relationships between CH Stokes~$V$ morphology, vertical magnetic field gradients, and velocity structuring have not been systematically evaluated or directly compared with standard atomic diagnostics under identical atmospheric conditions.

While \citet{malay_2026} examined G-band intensity brightness as a proxy-magnetometer across various magnetic configurations, a complete physical diagnostic of these magnetic elements requires probing their polarimetric response. In this Letter, we extend that framework by employing 3D MURaM radiation-MHD simulations coupled with polarized radiative transfer calculations to systematically investigate the Stokes~$V$ signatures in the CH-rich 430.4~nm region. We evaluate how these molecular polarization profiles respond to the line-of-sight ($los$) magnetic field ($B_{\mathrm{z}}$) and directly contrast their morphological behavior with the well-studied atomic Fe~I 630.15~nm line.

\section{Methodology}
We analyze realistic three-dimensional magneto-hydrodynamic (MHD) simulation snapshots computed with the MURaM code \citep{Schussler_Vogler_2003, Vogler_2005}, employing the same simulation setup and atmospheric configurations detailed in \citet{malay_2026}. The code solves the time-dependent, compressible MHD equations coupled with a non-grey radiative transfer scheme and a realistic equation of state. The computational domain spans $12\,\mathrm{Mm} \times 12\,\mathrm{Mm} \times 4\,\mathrm{Mm}$ with a uniform spatial resolution of $10\,\mathrm{km}$ in all directions. To represent strong plage (SP) environment, we select a simulation snapshot featuring a mean vertical magnetic field strength of $200\,\mathrm{G}$. 

Synthetic Stokes spectra are calculated using the RH 1.5D radiative transfer code \citep{Uitenbroek_RH_2001, Tiago_Periera_RH_2015}. Because the spectral features under investigation form predominantly within the lower photosphere where collisional processes dominate, we adopt the Local Thermodynamic Equilibrium (LTE) approximation \citep{Kiselman2000TheFO}. Radiative transfer calculations are performed across two distinct spectral windows: the CH-rich G-band region centered near 430.4~nm and the standard Fe~I 630.15~nm line. For the molecular G-band synthesis, we employ a modified CH model atom provided by H.~Uitenbroek, whereas the Fe~I lines are synthesized using the standard \texttt{Fe23.atom} model distributed with the RH code. Continuum intensities used for spectral normalization are computed separately by omitting explicit line opacities. The atomic and molecular configuration files used in this study are publicly accessible via a dedicated repository (\url{github.com/Astro-Falcon/Atomic-and-Molecular-Files}).

The MURaM simulations employ the Uppsala equation of state (EOS) tables \citep{Gustafsson_1975, Gustafsson_2008}, which account for molecular formation including the CH molecule. To ensure strict thermodynamic consistency, both the MURaM atmosphere and the subsequent RH~1.5D spectral synthesis adopt the solar elemental abundances of \citet{Asplund_2005}, utilizing an identical carbon abundance. Furthermore, because CH has negligible thermodynamic feedback on the background atmosphere, any minor residual differences in the detailed molecular equilibrium between the two numerical treatments would have only a marginal effect on the synthesized profiles and do not affect our spectropolarimetric conclusions.


While the extensive line blending of neighboring CH molecular transitions complicates the direct interpretation of emergent profiles, this region provides a highly sensitive diagnostic of localized photospheric magnetic structures. To establish a clear baseline for comparison, the highly magnetically sensitive Fe~I 630.15~nm atomic line pair is synthesized under identical atmospheric conditions. We quantify the resulting polarimetric quantities using Stokes~$V$  amplitude and area asymmetry diagnostics following the formulations detailed in \citet{Shelyag_2007_stokes}. These quantities are subsequently correlated with the $B_z$ component sampled directly at the geometric height corresponding to the $\tau_{500} = 1$ continuum optical depth surface within the MHD cube.

To characterize profile distortions, we take inspiration from the lobe classification approach of \citet{Khomenko_2005}, with minor adaptations. We first apply an amplitude threshold to the Stokes~$V$ signal to filter out weak polarization signatures and numerical noise. The noise-floor thresholds were determined from the Stokes~$V$ amplitude distributions over the simulation domain and correspond to the 95th percentile values, giving $V_{\rm thresh}=5\times10^{-9} \vspace{0.2cm}\mathrm{W\,m^{-2}\,Hz^{-1}\,sr^{-1}}$  for the Fe~I lines and $V_{\rm thresh}=2\times10^{-10} \vspace{0.2 cm} \mathrm{W\,m^{-2}\,Hz^{-1}\,sr^{-1}}$ for the CH lines. Pixels for which the maximum absolute Stokes~$V$ amplitude falls below the corresponding threshold are excluded from the analysis and assigned a lobe count of zero. For the remaining profiles, individual lobes are identified as local extrema whose amplitudes exceed 15\% of the maximum absolute Stokes~$V$ signal within that specific profile. This criterion suppresses minor numerical fluctuations while retaining physically meaningful polarization features. The total count of these verified local extrema establishes the final lobe classification, providing a quantitative metric for the morphological complexity of the Stokes~$V$ profiles.


\section{Results}

\begin{figure*}[t]
    \centering
    \includegraphics[width=0.95\textwidth, keepaspectratio]{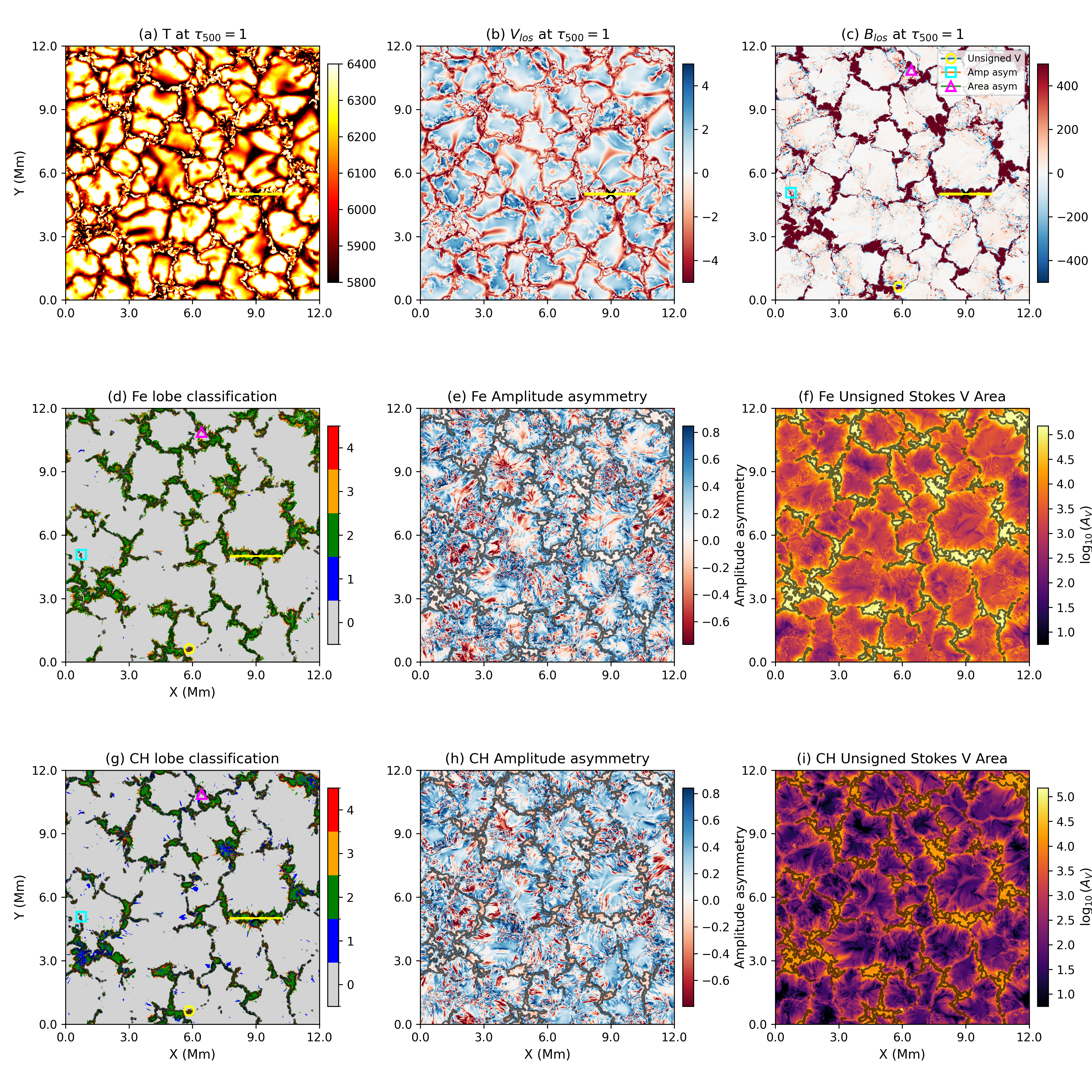}
    \caption{Spatial maps of thermodynamic, magnetic, and polarimetric diagnostics for the 200 G simulation at $\tau_{500} = 1$. Panels~(a-c) show the temperature, vertical velocity, and vertical magnetic field ($B_z$), respectively. Panels~(d) and (g) present the profile lobe classification for the Fe~I 630.15~nm line and the CH band at 430~nm, with black contours outlining strong magnetic concentrations ($|{B_z}| \approx 1 \,\mathrm{ kG}$). Panels~(e) and (h) display the dominant-lobe amplitude asymmetry ($\delta a_{\mathrm{dom}}$). Panels~(f) and (i) show the logarithm of the continuum-normalized, unsigned integrated Stokes~$V$ power ($\log_{10}(A_v)$). The horizontal slit and overlaid pixel markers indicate locations selected for detailed 1D profile analysis.}
    \label{fig:9panel}
\end{figure*}

Figure ~\ref{fig:9panel} presents the spatial distribution of the thermodynamic, magnetic, and polarimetric diagnostics derived from the radiative-MHD simulations.
The temperature map (panel~a) reveals a classic granular pattern, where hot granule interiors are surrounded by cooler intergranular lanes. Notably, within these cool lanes, localized, intense thermal enhancements are visible, corresponding to magnetic bright points where evacuation allows us to see deeper, hotter layers.
The vertical velocity map (panel~b) illustrates the convective velocity fields, characterized by broad upflows inside granules and narrow, concentrated downflows confined to the intergranular spaces.
The $B_z$ map (panel~c) confirms that strong magnetic flux concentrations are preferentially confined within these downflow lanes, tracking the convective collapse and flux concentration mechanisms described by \citet{parker_1978, Spruit_1979, Schussler_2003}.
A horizontal slit overplotted across panels~(a)-(c) marks the spatial trajectory from which 1D profiles are extracted for detailed analysis in later sections.

The quantitative distribution of the lobe classes further highlights the differences between the two diagnostics. Among the classified profiles ($L=1$--4; see Table~\ref{tab:lobe_distribution} in Appendix~\ref{sec:appendix_tables}), the Fe~I profiles are strongly dominated by the two-lobed class ($L=2$), accounting for 69.12\% of the population, compared with 58.10\% for CH. In contrast, single-lobed profiles ($L=1$) constitute 17.76\% of the CH population, whereas they account for only 0.68\% of the Fe~I profiles. The four-lobed class ($L=4$) also has a larger contribution in CH (9.04\%) than in Fe~I (5.98\%). These differences demonstrate the broader diversity of lobe morphologies exhibited by the CH profiles compared with the predominantly two-lobed Fe~I profiles.


The lobe-classification maps for Fe~I 630.15~nm and CH 430~nm (panels~d and g) reveal that complex Stokes~$V$ profile morphologies occur predominantly within regions of high magnetic field. The overplotted $|B_z| \approx 1\,\mathrm{kG}$ contours closely track the regions where multi-lobed profiles are detected, establishing a spatial link between structural complexity and intense magnetic concentrations. In both diagnostics, conventional two-lobed profiles dominate the interiors of the magnetized lanes. Conversely,  three- and four-lobed profiles occur preferentially along the boundaries of these strong-field features, where steep spatial gradients in both velocity and magnetic field vectors are most pronounced \citep{Khomenko_2005, Shelyag_2007_stokes}. Compared to the atomic Fe~I distribution, the molecular CH classification map appears significantly more fragmented and features isolated patches of complex profiles. This structural difference reflects the impact of extensive molecular line blending and the distinct atmospheric layers sampled by the overlapping CH transitions.

The spatial behavior of the Stokes~$V$ amplitude asymmetry (panels~e and h) exhibits a markedly different topology. This dominant-lobe amplitude asymmetry, $\delta a_{\mathrm{dom}}$, is defined as:
\begin{equation}
    \delta a_{\mathrm{dom}} = \frac{|V_{\mathrm{max}}| - |V_{\mathrm{min}}|}{|V_{\mathrm{max}}| + |V_{\mathrm{min}}|}
    \label{equa:amp_dom}
\end{equation}
where $V_{\mathrm{max}}$ and $V_{\mathrm{min}}$ represent the maximum positive and negative Stokes~$V$ extrema, respectively, located within the selected wavelength windows ($630.12\text{--}630.18\,\mathrm{nm}$ for Fe~I and $430.38\text{--}430.405\,\mathrm{nm}$ for CH). This definition remains robust when dealing with highly asymmetric and multi-lobed profiles because it evaluates the principal absolute extrema rather than relying on the identification of conventional, symmetric blue and red lobes relative to a nominal line center.

Unlike the lobe classifications, the amplitude asymmetry does not simply map the cores of the strongest magnetic concentrations. Instead, it forms a highly fragmented, filamentary network extending across both granular boundaries and intergranular spaces. This pattern is highly consistent with the known sensitivity of Stokes~$V$ asymmetries to steep vertical gradients in the vertical velocity and magnetic field vectors rather than to the local magnetic field strength alone \citep{Solanki_1993}.


Panels~(f) and (i) display maps of $\log_{10}(A_v)$, where $A_v$ represents the wavelength-integrated unsigned Stokes~$V$ area normalized by the local continuum intensity $I_c$. Physically, this quantity serves as a proxy for the total circular polarization power independent of its magnetic polarity, computed by integrating $|V(\lambda)|$ over the same wavelength windows specified for Equation~\eqref{equa:amp_dom}. The resulting spatial distributions reveal narrow, elongated structures that tightly follow the intergranular magnetic lanes outlined by the $1\,\mathrm{kG}$ contours.
In both Fe~I and CH, this polarization power is strongest within magnetized downflow lanes and drops sharply toward granule interiors. However, the CH map exhibits substantially higher contrast and sharper filamentary features than the Fe I map.
These narrow structures indicate that the CH Stokes~$V$ signal is highly sensitive to localized magnetic concentrations and atmospheric gradients. The enhanced contrast likely arises from the combined effects of molecular line formation, temperature sensitivity, and blending among neighboring CH transitions, which amplify spatial variations in the integrated polarization signal. The close correspondence between the high-$A_v$ filaments and the 1 kG contours further confirms that the strongest CH polarimetric signatures originate from the same magnetic flux concentrations responsible for the observed G-band bright-point phenomenon \citep{Berger_Title_1995, Schussler_2003, Shelyag_2004}.


\begin{figure*}[t!] 
    \centering
    \includegraphics[width=\textwidth, height = \textheight, keepaspectratio]{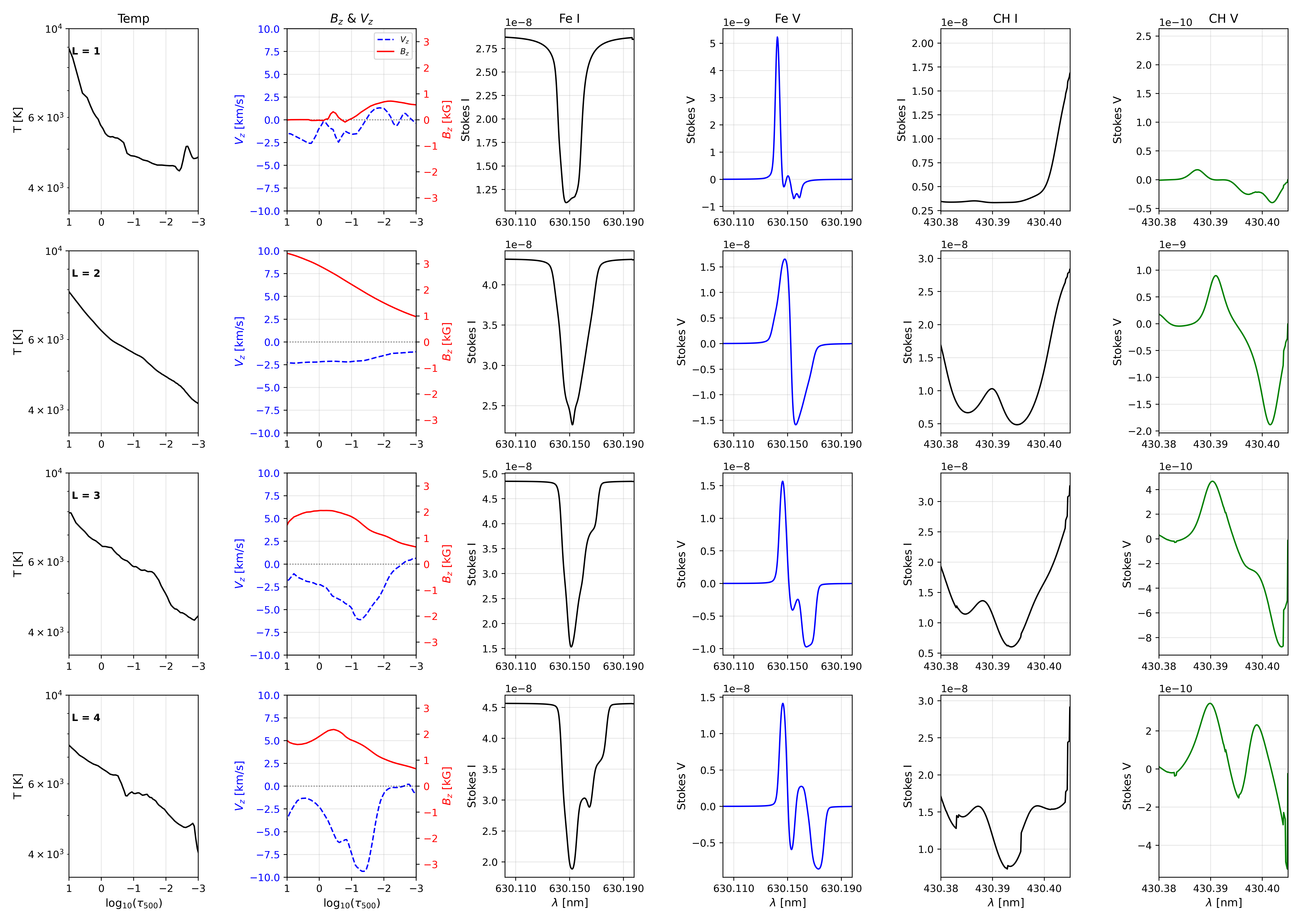}
    \caption{Vertical stratification and emergent Stokes profiles for representative pixels selected along the horizontal slit in Fig. \ref{fig:9panel}. Each row corresponds to a distinct Stokes~$V$ lobe class ($L=1\text{--}4$), where $L$ denotes the total number of detected significant extrema. From left to right, the panels display the temperature stratification as a function of $\log_{10}(\tau_{500})$, the vertical velocity ($v_z$, blue dashed) and magnetic field ($B_z$, red) stratification, and the emergent Stokes~$I$ and $V$ profiles for both the Fe~I 630.15~nm line and the CH band at 430~nm.}
    \label{fig:profileseek}
\end{figure*}

Figure \ref{fig:profileseek} illustrates representative atmospheric stratifications and the corresponding emergent Stokes profiles for pixels categorized by their Stokes~$V$ lobe class, progressing from $L=1$ to $L=4$. Here, the parameter $L$ defines the lobe class, representing the absolute number of significant local extrema detected within a single profile. Each row displays, from left to right, the vertical stratification of temperature as a function of $\log_{10}(\tau_{500})$, followed by the co-spatial vertical velocity ($v_z$) and vertical magnetic field ($B_z$) stratifications, and finally the emergent Stokes~$I$ and $V$ profiles for both the Fe~I 630.15~nm line and the CH molecular transitions near 430~nm. These examples demonstrate how the structural complexity of the atmosphere along the line of sight maps directly onto the morphology of the emergent polarization profiles.

A clear progression in vertical atmospheric structuring is observed as the lobe class increases. The $L=1$ row isolates single-lobed profiles, which typically arise in regions characterized by weaker magnetic fields or where a highly localized velocity configuration completely suppresses one of the regular polarity lobes. For these $L=1$ profiles, the underlying $los$ stratifications remain relatively smooth and monotonic, exhibiting minimal vertical fluctuations within the line-formation layers.

These atmospheric complexities are directly reflected in the emergent Stokes $V$ profiles, revealing a distinct divergence in behavior between the atomic and molecular lines. In the $L=1$ case, which isolates pixels where the molecular line is single-lobed, the atomic Fe~I line typically maintains a classic, nearly antisymmetric two-lobed Zeeman structure. This occurs because the local atmospheric conditions are insufficient to distort the standard atomic splitting. In contrast, even in these lower-complexity environments, the corresponding CH transitions already produce highly asymmetric, single-lobed profiles due to their inherent molecular structures and immediate line blending.

As the structural complexity increases to the multi-lobed classes ($L \ge 2$), both diagnostics undergo significant morphological degradation. The Fe~I profiles evolve from their regular two-lobed shapes into highly distorted, multi-lobed structures that directly mirror the strong vertical $los$ gradients and magnetic stratifications. The CH profiles exhibit an even more extreme structural evolution: they develop pronounced single-lobe dominance, multiple secondary extrema, and highly chaotic shapes. This response highlights how the molecular G-band signal can act as an incredibly sensitive amplifier of vertical velocity shears and localized magnetic variations within the deep solar photosphere.

\begin{figure*} 
    \centering
    \includegraphics[width=\textwidth]{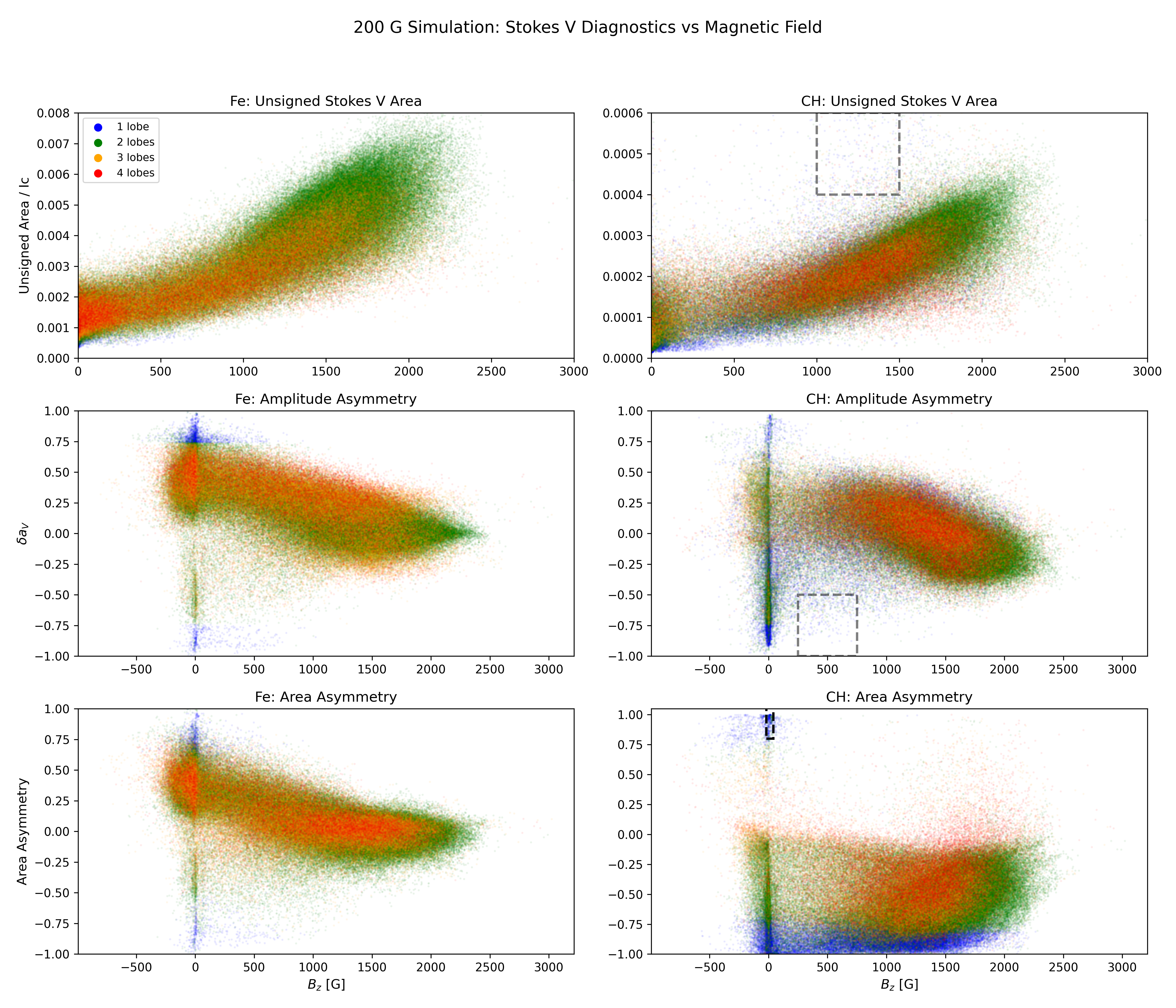}
    \caption{Scatter distributions of Stokes~$V$ diagnostics as a function of the local vertical magnetic field ($B_z$) at $\tau_{500} = 1$. The left and right columns correspond to the Fe~I 630.15~nm line and the CH band near 430~nm, respectively. From top to bottom, the panels display the continuum-normalized unsigned Stokes~$V$ area ($A_v$), the dominant-lobe amplitude asymmetry ($\delta a_{\mathrm{dom}}$), and the net area asymmetry ($\delta A_v$). Points are color-coded by their designated profile lobe class ($L=1\text{--}4$). The dashed boxes in the right column outline the anomalous profile populations discussed in the text.}
    \label{fig:parametercombined}
\end{figure*}

Figure~\ref{fig:parametercombined} compares the emergent Stokes~$V$ diagnostics of the atomic Fe~$I$ and molecular CH lines against the vertical magnetic field strength $B_z$ sampled at the $\tau_{500} = 1$ surface, with points color-coded by their profile lobe class $L$. The unsigned Stokes~$V$ area, $A_v$, represents the total wavelength-integrated absolute circular polarization signal normalized by the local continuum intensity, expressed as:
\begin{equation}
    A_v = \int_{\lambda_1}^{\lambda_2} \frac{|V(\lambda)|}{I_c} \mathrm{d}\lambda
\end{equation}
As shown in the top row, $A_v$ increases systematically with magnetic field strength for both lines, demonstrating that the total molecular circular polarization power moderately correlates with the local magnetic flux ($B_z$). Profiles belonging to higher-order lobe classes populate the upper envelope of both distributions, confirming a direct link between intense fields, steep vertical gradients, and structural profile complexity. However, the molecular CH distribution exhibits a larger overall scatter and a broader spread at intermediate field strengths than the atomic reference line, indicating a heightened sensitivity to localized atmospheric variations. The dashed box highlights an anomalous subset of CH profiles that exhibit unusually elevated unsigned areas at moderate field strengths, which is investigated further later in this section.

To investigate the height at which the magnetic field information is sampled by both lines, we performed response-function analysis \citep{carlos_2016} on 128 pixels along the horizontal slit shown in Fig.~\ref{fig:9panel} crossing a magnetic feature, with the detailed response functions for a representative pixel presented in Appendix~\ref{sec:appendix_response}. Using the wavelength-integrated absolute response of Stokes~$V$ to $B_z$, the response-weighted effective heights have mean values of $86.8\pm75.2$~km for Fe~I and $97.2\pm120.3$~km for CH. These broad distributions demonstrate that the magnetic sensitivity of both diagnostics extends over a substantial range of geometrical heights.

Furthermore, we examined the dependence of the correlation between the unsigned Stokes~$V$ area ($A_v$) and $B_z$ on the optical-depth surface at which the magnetic field is sampled across the full simulation domain ($N=1,440,000$ pixels). We repeated the Pearson correlation analysis over a range of $\tau_{500}$ values (see Table~\ref{tab:pearson_tau} in Appendix~\ref{sec:appendix_tables}). For Fe~I, the Pearson correlation coefficient reaches a maximum of $r=0.9458$ at $\tau_{500}=0.11$, while for CH it reaches a maximum of $r=0.7424$ at $\tau_{500}=0.09$. The corresponding mean geometrical heights of these optical-depth surfaces over the full domain are approximately $209 \pm 69$ km and $221 \pm 70$ km, respectively. Although the correlations are maximized at these higher atmospheric layers, the correlations at our chosen reference surface of $\tau_{500}=1$ remain robust ($r=0.8881$ for Fe~I and $r=0.6919$ for CH). These results indicate that neither diagnostic is characterized by a unique geometrical formation height. Thus, the $\tau_{500}=1$ magnetic field used in Figure~\ref{fig:parametercombined} is regarded as a common reference height for comparing the two diagnostics.


The dominant-lobe amplitude asymmetry ($\delta a_{\mathrm{dom}}$), evaluated using Equation~\eqref{equa:amp_dom}, reveals a stark topological divergence between the two diagnostics (middle row). The atomic Fe~I distribution remains balanced tightly around zero across all field strengths, indicating symmetric contributions from both positive and negative polarization lobes. Conversely, the CH line displays a pronounced skew toward negative values, with a significant concentration of points forming a long tail that extends toward extreme negative asymmetries. Crucially, the highlighted dashed region shows that these extreme CH asymmetries occur predominantly at low-to-moderate field strengths rather than within the most intense magnetic concentrations. This demonstrates that the severe distortion observed in the molecular profiles is not simply an artifact of stronger signals originating from stronger fields, but is driven by specific vertical atmospheric dynamics operating within weaker magnetic regimes.


A highly consistent behavior appears in the net area asymmetry ($\delta A_v$, bottom row), calculated using Equation~\eqref{equa:area_asym}. While the atomic Fe~I line maintains a highly symmetric distribution centered near zero, the molecular CH signatures display a striking, one-sided clustering dominated by negative net area values. A pronounced tail reaches down to extreme values ($\delta A_v \approx -1$), tracking the presence of highly irregular, single-lobed profiles. Additionally, a minor population of pixels exhibiting large positive area asymmetries is visible at weak field strengths, as outlined by the corresponding dashed box.
\begin{equation}
    \delta A_v = \frac{\int V d\lambda}{\int |V| d\lambda}
    \label{equa:area_asym}
\end{equation}
These fundamental differences originate from the distinct line-formation mechanisms governing the two diagnostics. The isolated atomic Fe~I transition responds predictably to the local stratifications, yielding balanced asymmetry distributions. In contrast, the molecular G-band feature consists of multiple, closely blended CH transitions characterized by a wide variety of effective Land\'{e} factors and line strengths. Crucially, the intrinsic blending of these overlapping molecular components can inherently produce skewed profiles and a non-zero net area asymmetry, even independently of line-of-sight velocity or magnetic field gradients. When further modulated by strong vertical velocity shears, this multi-component structure naturally yields highly skewed, morphologically complex polarization signatures that sample the deep solar photosphere with enhanced spatial contrast.

\begin{figure*} 
    \centering
    \includegraphics[width=\textwidth]{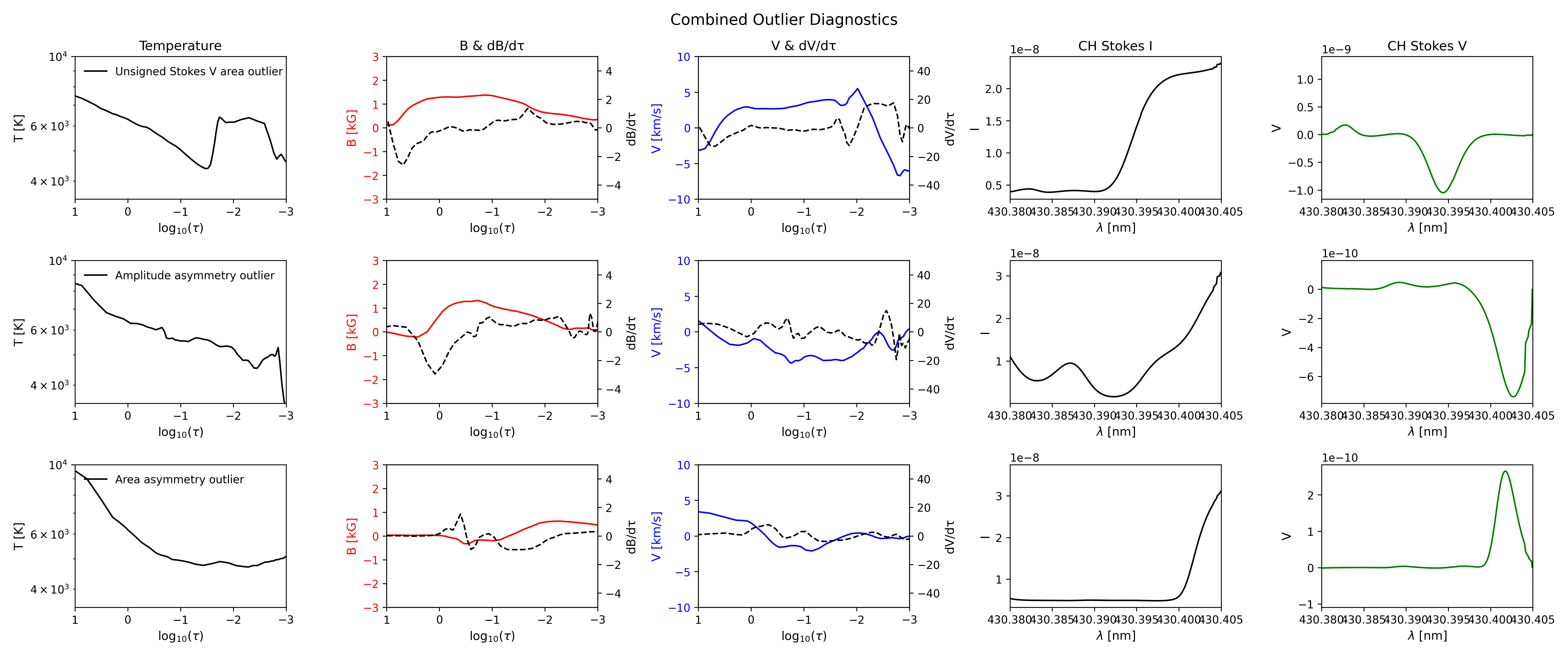}
    \caption{Vertical atmospheric stratifications and emergent spectropolarimetric profiles for the representative CH outlier pixels identified in Fig.~\ref{fig:parametercombined}. Each row corresponds to a distinct outlier class: unsigned Stokes~$V$ area outlier (top), dominant-lobe amplitude asymmetry outlier (middle), and net area asymmetry outlier (bottom). From left to right, the panels display the temperature stratification as a function of $\log_{10}(\tau_{500})$, the vertical magnetic field $B_z$ (red solid) alongside its vertical variations (black dashed), the vertical velocity $v_z$ (blue solid) alongside its vertical variations (black dashed), and the emergent Stokes~$I$ and $V$ profiles within the CH band near 430~nm. }
    \label{fig:erraticprofiles}
\end{figure*}

Figure~\ref{fig:erraticprofiles} presents representative vertical atmospheric stratifications and corresponding CH spectropolarimetric profiles for three distinct classes of outlier pixels identified from the unsigned area, amplitude asymmetry, and area asymmetry distributions. Each row isolates a single representative pixel chosen to illustrate the characteristic vertical structure of these anomalous features. From left to right, the panels display the vertical temperature stratification, the vertical magnetic field ($B_z$) along with its structural variations, the vertical velocity ($v_z$) profile, and the emergent molecular CH Stokes~$I$ and $V$ spectra. While these specific pixels provide clear physical case studies of the underlying vertical gradients, the broader spectropolarimetric variability and morphological consistency of these outlier sub-populations are evaluated systematically in the subsequent figure.

The unsigned-area outlier (top row) is primarily associated with strong, deeply penetrating magnetic fields that maintain their intensity across a broad range of optical depths. Because the underlying magnetic and velocity stratifications remain relatively smooth and monotonic, the resulting high $A_v$ value is driven by the overall amplitude and broad spectral footprint of the circular polarization signal, rather than by severe profile distortions or asymmetries.

In contrast, the amplitude-asymmetry outlier (middle row) originates under a fundamentally different atmospheric configuration. Here, the local magnetic field strength is lower, but the vertical stratifications display pronounced vertical variations. This vertical structuring generates a highly imbalanced CH Stokes~$V$ profile that is heavily dominated by a single polarity component. As a result, it yields an elevated dominant-lobe asymmetry ($\delta a_{\mathrm{dom}}$) despite maintaining a relatively modest integrated polarization power.

The area-asymmetry outlier (bottom row) showcases the most extreme spectropolarimetric distortion. The local magnetic field remains weak throughout the line-formation layers, yet the emergent CH Stokes~$V$ profile becomes almost completely single-lobed, with one polarity lobe nearly entirely suppressed. This extreme asymmetry is driven by the combined effects of complex vertical $los$ structuring and the multi-component nature of the blended CH transitions, generating the extreme net area asymmetry ($\delta A_v$).

\begin{figure*} 
    \centering
    \includegraphics[width=\textwidth]{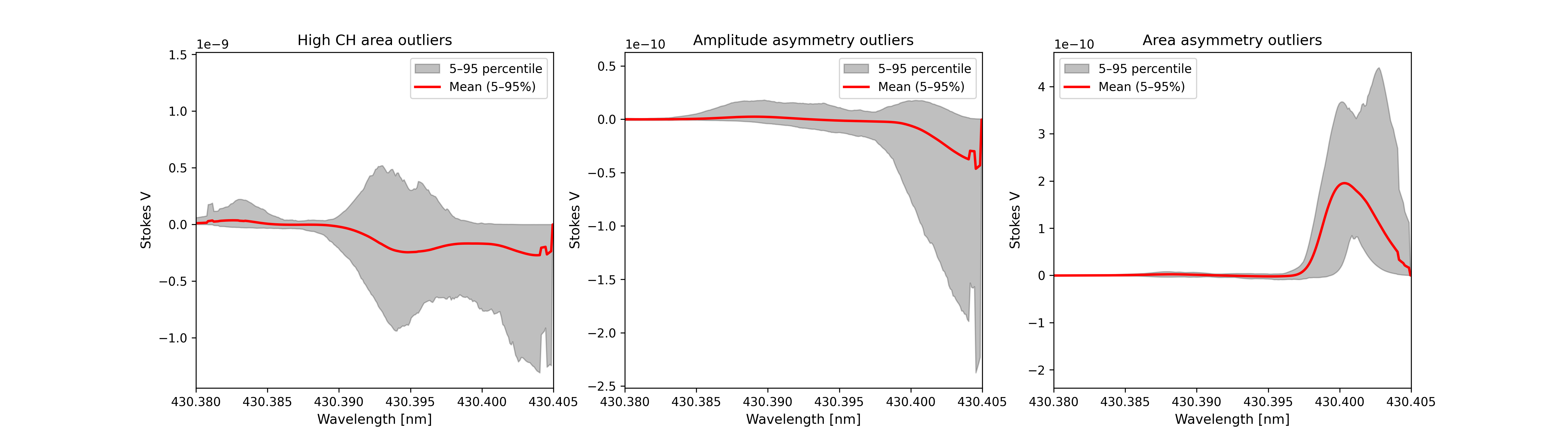}
    \caption{Ensemble behavior of emergent CH Stokes~$V$ profiles for the three classes of outliers identified in the scatter diagnostics. From left to right, the panels display the profiles corresponding to the high unsigned Stokes~$V$ area, extreme amplitude asymmetry, and extreme area asymmetry sub-populations. The gray shaded regions represent the 5th--95th percentile envelopes of the polarization signals to illustrate the structural spread across each sub-population, while the solid red curves track the respective ensemble mean profiles.} 
    \label{fig:outliermean}
\end{figure*}

Analyzing these individual case studies indicates that the three outlier classes are shaped by distinct physical regimes, where the total integrated area tracks deep, high-flux concentrations, and extreme asymmetries are driven by complex vertical stratifications and velocity shears. This physical interpretation is supported observationally by the varying degrees of spectral coherence and shape reproducibility demonstrated by their corresponding parent sub-populations in Figure~\ref{fig:outliermean}. Collectively, these features highlight the dual capability of CH G-band polarimetry to probe not only the absolute magnetic field strength but also the small-scale vertical gradients and radiative transfer dynamics operating within the deep solar photosphere.

Figure~\ref{fig:outliermean} illustrates the ensemble behavior of the CH Stokes~$V$ profiles for the three distinct outlier sub-populations. The gray shaded envelopes capture the 5th--95th percentile distribution of the individual spectral realizations, providing a visual measure of morphological variance, while the solid red curves define the corresponding ensemble averages.

The high unsigned-area outliers (left panel) display the highest degree of morphological diversity across the ensemble. The broad percentile envelope outlines a large variance in both the individual amplitudes and the zero-crossing positions of the Stokes~$V$ signals. Although individual profile shapes vary significantly from pixel to pixel, the ensemble average remains a broad, high-amplitude polarization signature. This indicates that this sub-population is fundamentally driven by a widespread enhancement in the total absolute circular polarization power, rather than by a singular, preferred profile morphology.

Conversely, the amplitude-asymmetry outliers (middle panel) show a strongly skewed and asymmetric ensemble distribution. The mean profile is characterized by a pronounced negative lobe located primarily toward the red wing of the spectral window, while the opposing polarity component remains severely diminished. The percentile envelope expands significantly toward longer wavelengths, reflecting substantial profile-to-profile variability.

The area-asymmetry outliers (right panel) present the most coherent and uniform ensemble behavior. The corresponding mean profile is dominated by a sharp, positive polarization lobe peaking near $430.401\,\mathrm{nm}$, while the opposite-polarity contribution is almost completely suppressed across the entire group. Unlike the other classes, the tight percentile envelope remains closely bound to this mean structure. While this structural uniformity suggests that multi-height line formation, vertical gradients, and molecular blending systematically favor a single polarity component in these regimes, definitively isolating and quantifying these individual contributions would require a comprehensive line-by-line forward modeling and polarimetric response function analysis. 

Collectively, these ensemble characteristics confirm that the three outlier populations represent distinct, physically decoupled spectropolarimetric regimes. The high unsigned-area profiles are defined by large polarization amplitudes and structural diversity, whereas the amplitude- and area-asymmetry groups track increasingly unidirectional, single-lobed signatures. The distinct behavior of the latter highlights the complex, highly non-linear formation dynamics inherent to the blended CH molecular polarization features in the deep solar atmosphere.

\section{Discussion and Conclusions}

In this work, we investigated the spectropolarimetric signatures of the CH G-band transitions near 430.4~nm under realistic three-dimensional magnetoconvective conditions. By utilizing radiation-MHD MURaM snapshots coupled with 1.5D polarized radiative transfer calculations, we evaluated the structural morphology, asymmetry characteristics, and magnetic sensitivity of these molecular Stokes~$V$ profiles, directly contrasting them with the widely implemented atomic Fe~I 630.15~nm diagnostic under identical atmospheric conditions. Our results yield three primary physical implications that enhance our understanding of solar photospheric magnetic diagnostics.

First, we have demonstrated that the wavelength-integrated unsigned CH Stokes~$V$ area ($A_v$) exhibits a moderate positive correlation with the local vertical magnetic field ($B_z$), reaching a maximum correlation at $\tau_{500} = 0.09$ while remaining robust at our $\tau_{500} = 1$ reference surface. For comparison, the Fe~I correlation is maximized at $\tau_{500} = 0.11$. Although the CH polarization power maps out a highly fragmented, filamentary spatial topology compared to the smoother Fe~I distribution, its positive statistical scaling with magnetic flux confirms a capability to diagnose localized magnetic elements. The high spatial contrast and sharp filamentary features observed in the CH maps indicate that G-band polarimetry is exceptionally sensitive to localized magnetic concentrations, providing a direct, physical diagnostic of the small-scale magnetic elements responsible for the observed G-band bright-point phenomenon \citep{Berger_Title_1995, Schussler_2003, Shelyag_2004}.

Our multi-pixel response-function analysis along a horizontal slit shows that the magnetic sensitivity extends over a broad range of photospheric heights, with mean response-weighted effective heights of $97.2\pm120.3$~km for CH and $86.8\pm75.2$~km for Fe~I. Furthermore, our whole-domain correlation analysis shows that the Pearson correlation reaches its maximum at $\tau_{500}=0.09$ for CH ($r=0.7424$) and at $\tau_{500}=0.11$ for Fe~I ($r=0.9458$), corresponding to mean geometrical heights of approximately $221 \pm 70$ km and $209 \pm 69$ km, respectively. These results indicate that neither diagnostic is characterised by a unique formation height. Therefore, the $\tau_{500}=1$ magnetic field used in our correlations should be regarded as a common reference surface for comparing the two diagnostics, rather than as the unique formation height of either line.


Second, our results reveal that the structural morphology of the emergent CH profiles encodes vital information regarding vertical photospheric gradients that is lost in conventional atomic observations. While the atomic Fe~I profiles are heavily dominated by regular, antisymmetric two-lobed Zeeman signatures over the vast majority of the simulation domain (Fig.~\ref{fig:9panel} and Fig.~\ref{fig:profileseek}), the CH transitions frequently exhibit highly distorted single-lobed, three-lobed, and higher-order multi-lobed structures. Rather than representing numerical noise or uninterpretable complexity, these multi-lobed profiles are highly concentrated along the boundaries of strong-field features where steep spatial gradients in both velocity and magnetic field vectors are most pronounced. Because the overlapping CH transitions sample different, narrow layers of the deep photosphere, they act as sensitive, localized amplifiers of vertical velocity shears and magnetic variations along the line of sight.

Third, we have established that the extreme asymmetries observed in the CH Stokes~$V$ profiles are not a consequence of stronger polarimetric signals originating from stronger fields, as the scatter distributions in Fig.~\ref{fig:parametercombined} show that extreme amplitude and area asymmetries peak within low-to-moderate field regimes. Our analysis of individual outlier profiles (Fig.~\ref{fig:erraticprofiles}) and ensemble averages (Fig.~\ref{fig:outliermean}) indicates that while steep vertical velocity shears and magnetic field gradients strongly amplify these distortions via differential Zeeman splitting and localized Doppler shifts, the intrinsic blending among overlapping CH molecular transitions can itself generate pronounced profile asymmetries, including a non-zero net area asymmetry, independently of line-of-sight atmospheric gradients. 

Collectively, these findings demonstrate that while the molecular CH G-band transitions present a highly non-linear and complex diagnostic, they yield a substantially richer description of the physical state of the atmospheric plasma than can be captured by polarization amplitudes alone. Traditional Zeeman-based inversion methods are fundamentally ill-suited to interpret these highly asymmetric and single-lobed profiles. Consequently, exploiting the full diagnostic potential of G-band polarimetry will require the development of specialized spectropolarimetric inversion techniques tailored to multi-component molecular line formation. Future high-resolution spectropolarimetric observations from state-of-the-art facilities, such as the Daniel K. Inouye Solar Telescope (DKIST) and the European Solar Telescope (EST), can actively exploit these molecular diagnostics to probe the highly structured vertical layers of the deep solar photosphere, offering a powerful and complementary perspective to conventional atomic diagnostics.

\begin{acknowledgments}
The authors thank Dr. Han Uitenbroek for kindly providing the modified CH molecular model and associated spectroscopic data used in the RH 1.5D radiative transfer calculations. His support and valuable discussions regarding the synthesis of molecular polarization signals in the G-band greatly facilitated this work.

N.Y. acknowledges the support received from the DST INSPIRE Faculty Grant (IF21-PH-268), CSIR-ASPIRE grant (03WS[57291]/2023) and the SERB MATRICS grant (MTR/2023/001332).
\end{acknowledgments}

\appendix
\restartappendixnumbering

\section{Response Functions}
\label{sec:appendix_response}

\begin{figure}[ht]
    \centering
    \includegraphics[width=\textwidth]{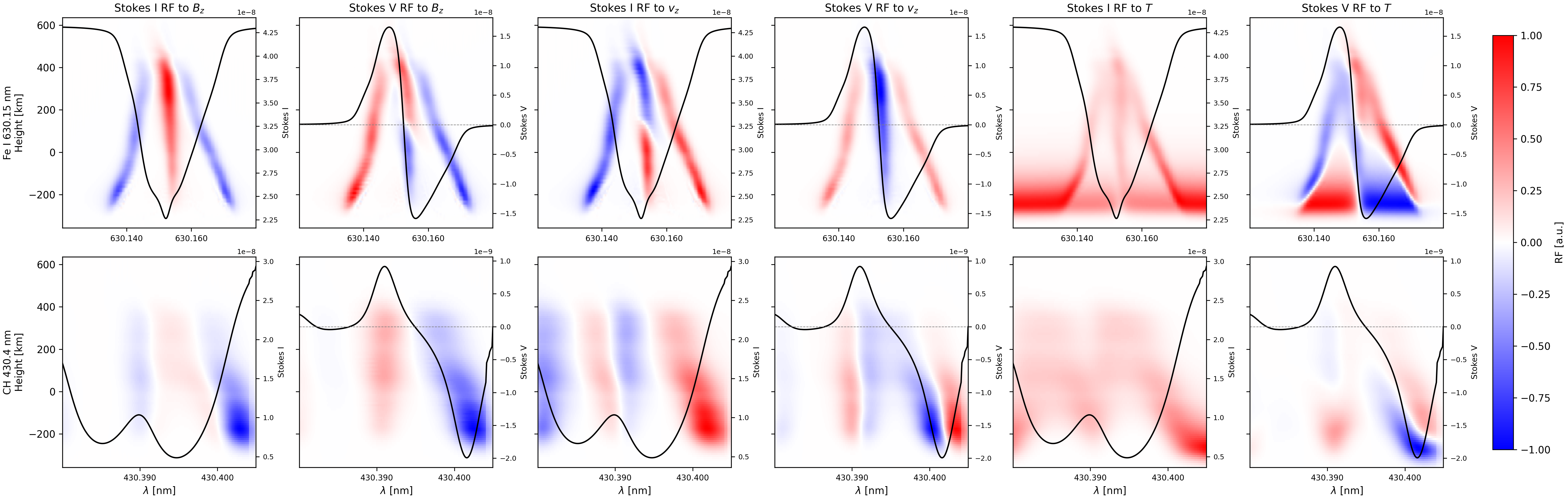}
    \caption{Response functions of Stokes~$I$ and $V$ to perturbations in the magnetic field ($B_z$), vertical velocity ($v_z$), and temperature ($T$) for the representative $L=2$ pixel shown in Figure~\ref{fig:profileseek}. The top and bottom rows show the Fe~I 630.15~nm and CH 430.4~nm lines, respectively, with the six columns displaying the responses of Stokes~$I$ and $V$ to $B_z$, $v_z$, and $T$ from left to right. Black curves show the emergent Stokes profiles, and the color scale indicates the normalized response function (red positive, blue negative).}
    \label{fig:response_functions}
\end{figure}

To illustrate the vertical sensitivity of the atomic and molecular diagnostics, Figure~\ref{fig:response_functions} displays the response functions of Stokes~$I$ and $V$ to perturbations in the magnetic field, vertical velocity, and temperature for a representative pixel. The response functions exhibit both wavelength- and height-dependent structures, demonstrating that both diagnostics are sensitive to an extended range of atmospheric heights rather than to a single geometrical layer.

\section{Additional Statistical Summaries}
\label{sec:appendix_tables}

To supplement the quantitative results discussed in Section~3, Table~\ref{tab:lobe_distribution} details the percentage distribution and total pixel counts of the Stokes~$V$ lobe classes ($L=1\text{--}4$) across the full simulation domain; unclassified profiles falling below the amplitude noise floor ($L=0$) are excluded from the normalization. Table~\ref{tab:pearson_tau} summarizes the Pearson correlation coefficients between the unsigned Stokes~$V$ area ($A_v$) and the vertical magnetic field ($B_z$) sampled across continuum optical-depth ($\tau_{500}$) surfaces. The sampled optical-depth surfaces were generated using a geometric progression, and only a representative subset spanning the correlation peak is listed. Each correlation coefficient is computed over the full simulation domain ($N=1,440,000$ pixels), with the maximum value for each diagnostic highlighted in bold.

\begin{table}[ht]
    \centering
    \caption{Percentage distribution of Stokes~$V$ lobe classes for Fe~I and CH across the full simulation domain.}
    \label{tab:lobe_distribution}
    \begin{tabular}{lcc}
        \hline
        \hline
        Lobe class & Fe~I (\%) & CH (\%) \\
        \hline
        $L=1$ (Single-lobed) & 0.68 & 17.76 \\
        $L=2$ (Two-lobed) & 69.12 & 58.10 \\
        $L=3$ (Three-lobed) & 24.22 & 15.10 \\
        $L=4$ (Four-lobed) & 5.98 & 9.04 \\
        \hline
        Total Classified Pixels & 288,339 & 246,501 \\
        \hline
    \end{tabular}
\end{table}

\begin{table}[ht]
    \centering
    \caption{Pearson correlation coefficients between $A_v$ and $B_z$ sampled at representative $\tau_{500}$ surfaces.}
    \label{tab:pearson_tau}
    \begin{tabular}{ccc}
        \hline
        \hline
        $\tau_{500}$ & Fe~I ($r$) & CH ($r$) \\
        \hline
        1.00 & 0.8881 & 0.6919 \\
        0.21 & 0.9406 & 0.7366 \\
        0.17 & 0.9434 & 0.7394 \\
        0.14 & 0.9452 & 0.7414 \\
        0.11 & \textbf{0.9458} & 0.7423 \\
        0.09 & 0.9452 & \textbf{0.7424} \\
        0.08 & 0.9435 & 0.7415 \\
        0.06 & 0.9409 & 0.7397 \\
        0.05 & 0.9371 & 0.7370 \\
        \hline
    \end{tabular}
\end{table}

\newpage

\bibliography{sample701}{}
\bibliographystyle{aasjournalv7}

\end{document}